\documentclass[preprint,10pt]{elsarticle}
\usepackage[margin=0.75in]{geometry}
\usepackage{amsmath}
\usepackage{booktabs}
\usepackage{lastpage}
\usepackage{fancyhdr}
\usepackage{siunitx}
\usepackage{hyperref}
\usepackage{tabularx}
\usepackage[labelfont=bf]{caption}
\usepackage{pgfplots}
\pgfplotsset{compat=1.18}
\usepackage{tikz}
\usepackage{titlesec}
\usepackage{subcaption}
\usepackage{multirow}
\usepackage{etoolbox}
\usetikzlibrary{calc}
\titleformat{\section}
  {\normalfont\large\bfseries}
  {\thesection}
  {1em}
  {}

\titleformat{\subsection}
  {\normalfont\normalsize\bfseries}
  {\thesubsection}
  {1em}
  {}

\titleformat{\subsubsection}
  {\normalfont\normalsize\itshape}
  {\thesubsubsection}
  {1em}
  {}
\makeatletter

\patchcmd{\pprintMaketitle}
  {\hrule\vskip12pt}
  {}
  {}
  {}

\patchcmd{\pprintMaketitle}
  {\hrule}
  {}
  {}
  {}

\makeatother

\journal{Powder Technology}
\fancypagestyle{plain}{
    \fancyhf{}
    \fancyfoot[L]{\footnotesize iong et al.}
    \fancyfoot[R]{\footnotesize Page \thepage\ of \pageref{LastPage}}

}

\begin{document}

\begin{frontmatter}

% Title
\title{CarboSAMY: An Automated Deep-Learning Workflow for Characterizing Carbonaceous Particles in Transmission Electron Microscopy Images}

% Authors
\author[ubc]{Ethan T. Xiong}
\author[ubc]{Nishan Sapkota}
\author[nrc2]{James Tordiff}
\author[ubc,nrc]{Timothy A. Sipkens}
\author[ubc]{Steven N. Rogak}

\affiliation[ubc]{
    organization={Department of Mechanical Engineering, University of British Columbia},
    city={Vancouver},
    state={British Columbia},
    country={Canada}
}

\affiliation[nrc]{
    organization={Metrology Research Centre, National Research Council Canada},
    city={Ottawa},
    state={Ontario},
    country={Canada}
}

\affiliation[nrc2]{
    organization={Nanotechnology Research Centre, National Research Council Canada},
    city={Ottawa},
    state={Ontario},
    country={Canada}
}

% Abstract
\begin{abstract}
Transmission electron microscopy (TEM) images provide direct information on nanoparticle morphology, but quantitative analysis remains labor-intensive, with image segmentation being particularly challenging for heterogeneous particles and complex grid backgrounds.  Carbonaceous particles, displaying complex morphologies, often with low contrast on carbon substrates, are especially challenging. Recent advances in machine learning have opened new opportunities for automated image processing. Here, we present CarboSAMY, two-stage deep-learning technique combining You Only Look Once (YOLO) with the Segment Anything Model for Microscopy (µSAM) to address these challenges in TEM image analysis. YOLO identifies particle-containing regions of interest and classifies objects (e.g., tar balls and aggregates), after which CarboSAM, a µSAM model fine-tuned for nanoparticle aggregates, generates binary segmentation masks. CarboSAMY is implemented at two levels, namely CarboSAMY-agg and CarboSAMY-pp. CarboSAMY-agg segments the images at the aggregate level with a mean intersection-over-union (IoU) score of ~93\% on carbon film grids and ~89\% on lacey carbon grids. CarboSAMY-pp segments individual primary particles with a mean bias of 11\% in primary particle diameter relative to manual measurements, compared to 40\% and 57\% for the CHT and SAGE, respectively. 
The novel 2-stages workflow appears to be adaptable to other nanoparticle systems with complex morphologies, such as welding fumes and metal oxide nanoparticles, with modest additional training data.
\end{abstract}

% Keywords

\end{frontmatter}

\section{Introduction}

Carbonaceous particles emitted by incomplete combustion have significant impacts on climate, air quality, and human health~\cite{Bond2013}. These particles include several types with distinct morphologies. Soot typically forms irregular, fractal-like aggregates of near-spherical primary particles~\cite{Dastanpour2016Improved}, whereas tar balls, which are common in biomass-burning smoke, are amorphous, nearly spherical organic particles~\cite{Posfai2004,China2013}. The morphology of carbonaceous particles influences their properties, transport, and environmental impacts. Transmission electron microscopy (TEM) is one of the most direct methods for examining the morphology of soot and other particulate materials~\cite{Dastanpour2016}. However, extracting quantitative parameters from TEM images remains labour-intensive and time-consuming. Low contrast between particles and the background, together with variations in particle type and morphology, can make conventional image-processing tools unreliable, resulting in a continued reliance on manual analysis.

TEM image characterization commonly relies on image-analysis methods to extract soot morphology, with quantitative analysis typically divided into aggregate-level segmentation and primary-particle sizing~\cite{Sipkens2023Overview}. Existing aggregate-segmentation approaches include Otsu thresholding~\cite{Otsu1979}, active-contour methods~\cite{Paz2022ActiveContour}, trainable Weka segmentation~\cite{ArgandaCarreras2017Weka,Altenhoff2020Soot}, clustering-based approaches such as k-means~\cite{Sipkens2021KMeans}, and convolutional-neural-network methods such as Carboseg~\cite{Sipkens2021}. Otsu thresholding is simple and widely used but often requires substantial morphological pre- and post-processing, while active-contour methods may require user initialization. More advanced approaches such as k-means, Weka, and Carboseg generally improve on simple thresholding for non-ideal images~\cite{Sipkens2023Overview}. A more detailed comparison of the performance and limitations of these methods is provided by Sipkens et al.~\cite{Sipkens2023Overview}. The resulting aggregate segmentation masks provide some morphological information, such as particle projected area diameter, and can also serve as inputs to primary-particle sizing methods. Primary-particle analysis methods can be divided into sizing methods, such as the pair correlation method (PCM)~\cite{Dastanpour2016} and Euclidean distance mapping with surface-based scale analysis (EDM-SBS)~\cite{Bescond2014}, which estimate characteristic primary-particle size without explicitly segmenting each particle, and extraction methods that identify individual primary particles. The latter include the circular Hough transform (CHT)~\cite{Grishin2012}, EDM combined with watershed segmentation (EDM-WS)~\cite{DeTemmerman2014}, and, more recently, SAGE, a Mask R-CNN-based deep-learning model~\cite{Day2025SAGE}. By identifying individual primary particles, these extraction methods also enable direct analysis of primary-particle size distributions. While these methods do not directly use the aggregate-level segmentation, that mask can be used to filter the primary particles erroneously found in the background and to assign the primaries to an aggregate. Several of these methods are integrated into the \texttt{atems} package for automated carbonaceous-particle TEM analysis~\cite{Sipkens2024atems}.

Although these methods can perform well under suitable imaging conditions, their performance can degrade for non-ideal TEM images with weak particle-to-background contrast, non-particle structures, or multiple particle types. Such conditions are common in practical TEM analysis. For example, wildfire samples can contain soot aggregates alongside other carbonaceous particles, including tar balls~\cite{China2013,Posfai2004}. Lacey carbon grids also introduce strong contrast variations and background structures that can interfere with segmentation~\cite{Sipkens2021}. Under these conditions, the challenge is not only to separate particles from the background, but also to identify which regions contain target particles and determine the particle type present. Segmentation of non-target regions can propagate errors into downstream morphology and primary-particle measurements~\cite{Sipkens2021,Day2025SAGE}.

These challenges have motivated the increasing use of deep-learning methods for microscopy image analysis. Beyond segmentation, Haffner-Staton et al.~\cite{HaffnerStaton2022} used a ResNet-based CNN to distinguish soot from non-soot carbonaceous particles in TEM images. Object-detection models provide a complementary capability by first localizing and classifying particles. You Only Look Once (YOLO) is a single-stage object detector that predicts object locations and class labels directly from an image in a single inference pass, without requiring a separate region-proposal stage~\cite{Redmon2016YOLO}. Although originally developed for natural images, YOLO-based approaches have also been applied to microscopy, including the detection of cells and aggregates in microdroplet images~\cite{Howell2022YOLOMicrodroplets} and nanoparticles in TEM images~\cite{Genc2025YoloSAM}. However, YOLO has not previously been applied to the detection and classification of carbonaceous particles in TEM images.

Object localization alone does not provide the pixel-level boundaries required for morphology analysis. The Segment Anything Model (SAM), introduced by Meta AI, provides a promptable segmentation framework that generates masks from prompts such as points or bounding boxes~\cite{Kirillov2023SAM}. $\mu$SAM extends this framework to microscopy by providing models adapted to light- and electron-microscopy images and supporting further fine-tuning for application-specific image domains~\cite{Archit2025MicroSAM}. In this work, $\mu$SAM is used as the base segmentation model, while a soot-specific variant, termed \textit{CarboSAM}, is obtained by fine-tuning $\mu$SAM on TEM images of carbonaceous particles. CarboSAM is therefore distinct from the general $\mu$SAM model and is specifically adapted for segmentation of carbonaceous particles.

This paper presents CarboSAM with YOLO-guiding for carbonaceous aerosol particles (CarboSAMY), an automated two-stage deep-learning framework that combines YOLO-based particle detection and classification with $\mu$SAM-based segmentation. The framework is applied at both the aggregate and primary-particle levels. CarboSAMY-agg performs aggregate-level segmentation, comparable in objective to methods such as k-means and Carboseg, while CarboSAMY-pp performs direct primary-particle extraction, similar in objective to methods such as SAGE. The performance of both models is first evaluated on typical soot TEM images through comparison with existing segmentation and primary-particle analysis methods. CarboSAMY is then applied to more challenging TEM images containing multiple particle classes and complex backgrounds, including lacey carbon grids, to evaluate its ability to process images that are difficult to analyze using conventional methods.

\section{Methodology}

The goal of the CarboSAMY framework is to generate accurate binary masks from TEM images for quantitative particle morphology analysis. These masks serve as the basis for subsequent morphological measurements and model evaluation.

\subsection{Model Architecture}

\begin{figure}[htbp]
    \centering
    \includegraphics[width=0.75\textwidth]{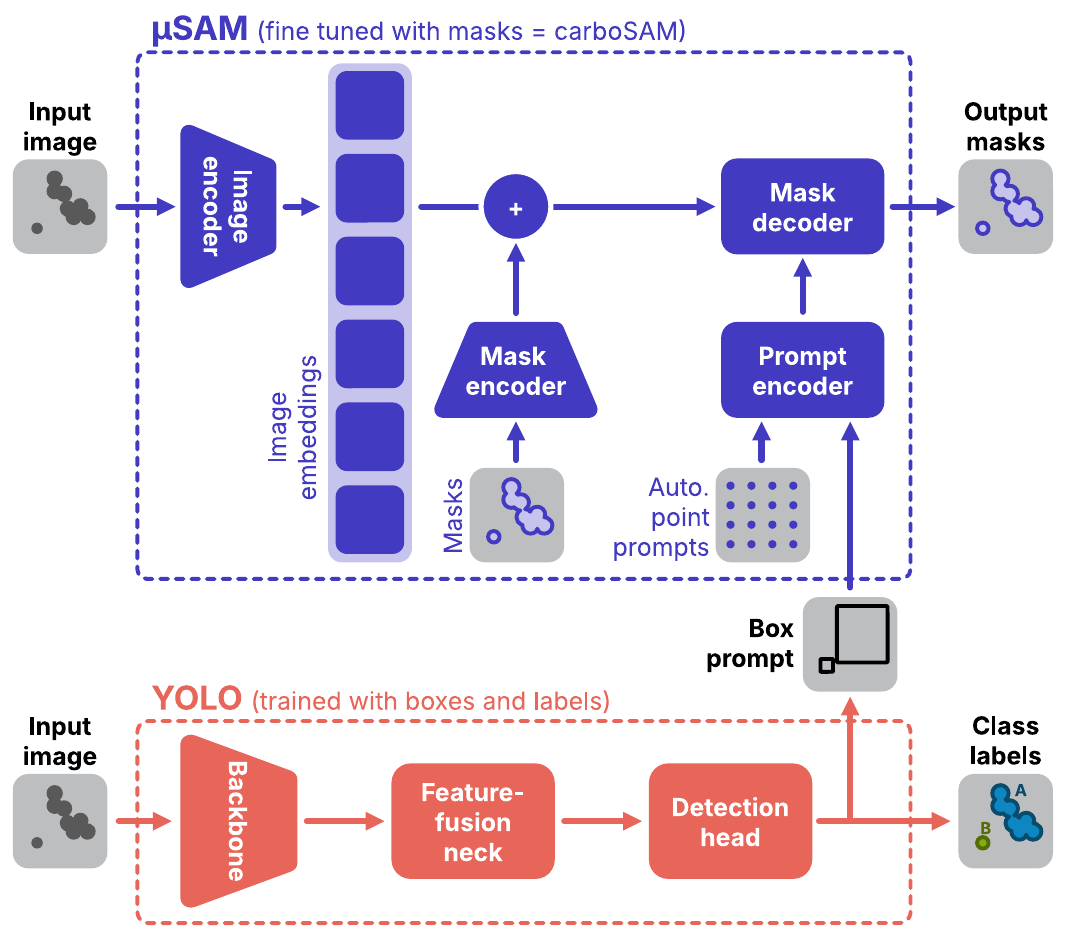}
    \caption{Architecture of the CarboSAMY framework. Top: CarboSAM, the $\mu$SAM model fine-tuned on TEM image--mask pairs. An image encoder converts the input image into image embeddings, which can be combined with an optional mask encoding. A prompt encoder encodes either automatically generated point prompts or bounding-box prompts, and a mask decoder combines the image and prompt embeddings to produce the output masks. Bottom: YOLO, trained with bounding boxes and class labels. A backbone extracts image features, a feature-fusion neck combines them across spatial scales, and a detection head predicts bounding boxes and class labels. In CarboSAMY, the YOLO bounding boxes serve as box prompts for CarboSAM.}
    \label{fig:CarboSAMY_architecture}
\end{figure}

YOLO is used in this work for particle detection and classification. YOLO follows a single-stage object-detection architecture in which a feature-extraction backbone processes the input image, a feature-fusion neck combines features across spatial scales, and a detection head predicts object bounding boxes and class labels~\cite{Redmon2016YOLO}, as shown in Figure~\ref{fig:CarboSAMY_architecture}. YOLO formulates object detection as a direct prediction problem and performs detection across the full image in a single network evaluation. This single-stage design reduces computational time by avoiding the region-proposal stage, which is common in two-stage object detectors~\cite{Redmon2016YOLO}.

In this work, YOLO26~\cite{Jocher2026YOLO26} was used without modification to its underlying architecture. The YOLO26 backbone extracts hierarchical image features using convolutional and cross-stage partial blocks, and the neck combines features at multiple spatial scales through aggregation of top-down and bottom-up features. Multi-scale features are then passed to an anchor-free detection head for localization and classification~\cite{Jocher2026YOLO26}. For the present application, the predicted bounding boxes and particle-class labels are used to identify particle-containing regions of interest (RoI) for segmentation.

$\mu$SAM~\cite{Archit2025MicroSAM} is used for prompt-based segmentation of particles in TEM images. It builds on the Segment Anything Model (SAM)~\cite{Kirillov2023SAM} framework, which consists of an image encoder, a prompt encoder, and a mask decoder. The upper portion of Figure~\ref{fig:CarboSAMY_architecture} illustrates this segmentation workflow. The image encoder, based on a Vision Transformer (ViT) that represents image information using learned patch-based features~\cite{Kirillov2023SAM}, first converts the input TEM image into image embeddings containing the visual features required for segmentation. The prompt encoder then converts user- or model-provided prompts into prompt embeddings. These prompts may be individual points, an automatically generated grid of points, or bounding boxes identifying the region corresponding to a particle. An optional mask input can also be encoded and combined with the image embeddings. The mask decoder then combines the image and prompt embeddings to generate the final segmentation mask. In this work, $\mu$SAM was further fine-tuned on TEM images of carbonaceous particles. The resulting fine-tuned model is hereafter referred to as \textbf{CarboSAM}.

\subsection{CarboSAMY Inference Workflow}

\begin{figure}[t]
    \centering
    \includegraphics[width=\textwidth]
        {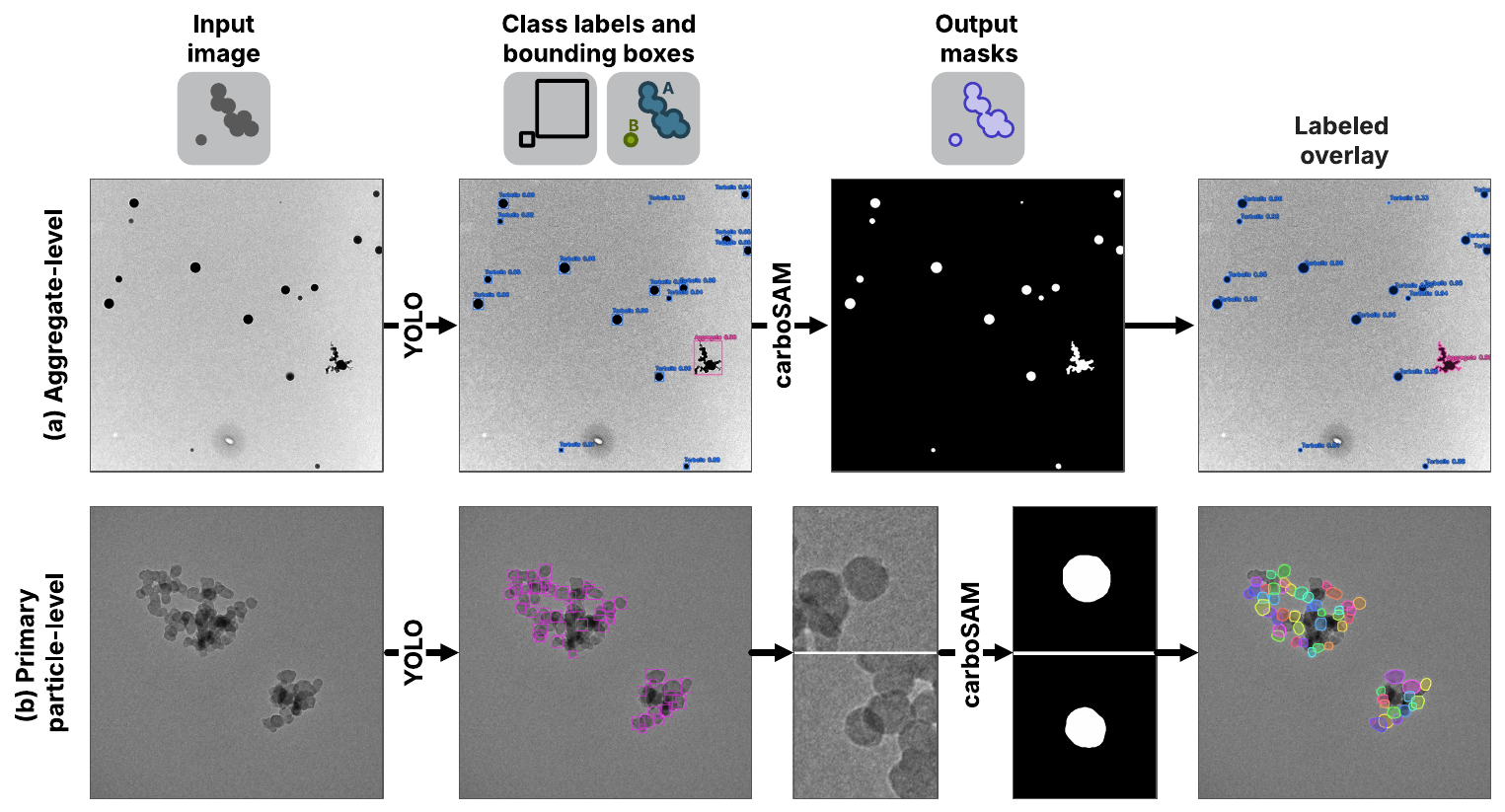}
    \caption{CarboSAMY inference workflow for aggregate-level segmentation (a) and primary-particle extraction (b). YOLO detects (and, at the aggregate level, classifies) particles, and its bounding boxes prompt CarboSAM-seg or CarboSAM-pp, respectively, to produce binary masks, which are mapped back onto the original image to give the labelled overlay.}
    \label{fig:CarboSAMY_workflow}
\end{figure}

CarboSAMY combines YOLO26 object detection and classification with $\mu$SAM prompt-based segmentation. Separate implementations were developed for aggregate-level segmentation (CarboSAMY-agg) and primary-particle extraction (CarboSAMY-pp); the inference workflow for each is shown in Figure~\ref{fig:CarboSAMY_workflow}. Although both implementations follow the same two-stage architecture, they use separately trained models and different annotation strategies because the objects targeted by the two workflows differ substantially in scale and morphology. For both workflows, YOLO model training was performed through the Ultralytics Platform~\cite{UltralyticsPlatform}, while $\mu$SAM fine-tuning was performed locally using the $\mu$SAM plugin on Napari~\cite{Archit2025MicroSAM,chiu2022napari}.

For CarboSAMY-agg, YOLO was trained using TEM images annotated with bounding boxes and two particle classes, soot aggregates and tar balls. The segmentation model was fine-tuned using paired TEM images and binary particle masks. For CarboSAMY-pp, YOLO was trained using bounding boxes identifying visible primary particles as a single class, and the segmentation model was fine-tuned using image crops and masks delineating individual primary particles. Example YOLO labels and CarboSAM image-mask pairs can be found in Figure~\ref{fig:training_label_examples}. The training datasets included wildfire/biomass-burning~\cite{Nikookar2025WildfireDataset} and laboratory-generated soot~\cite{Sapkota2026,Sapkota2026InPrep}, with different source compositions for each model and examples containing lacey carbon grids. Model-specific training and validation sizes, annotation counts, particle sources, and estimated dataset preparation times are summarized in Table~\ref{tab:training_dataset}.

During inference, the appropriate YOLO model identifies candidate objects in the full TEM image. Each detected region is cropped, and its bounding box is used to prompt the corresponding CarboSAM model. The resulting mask is then mapped back to the original image coordinates. For CarboSAMY-agg, masks from accepted detections are combined into a full-image binary mask, while the associated particle-class labels and confidence scores are retained. For CarboSAMY-pp, individual primary-particle masks are retained separately and associated with their corresponding aggregates for downstream sizing analysis.

Morphological measurements were obtained from the resulting masks using the \texttt{atems} analysis workflow~\cite{Sipkens2024atems}. The projected area of each segmented primary particle was calculated from its mask pixel count and the TEM image calibration. Its area-equivalent diameter was defined as the diameter of a circle with the same projected area. The aggregate-level mean primary-particle diameter was then calculated as the arithmetic mean of the individual primary-particle diameters assigned to that aggregate. Retaining the individual measurements also enabled primary-particle size distributions to be examined.

CarboSAMY-pp targets primary particles whose projected boundaries are sufficiently distinguishable for individual measurement. Strongly overlapping particles or those without clearly resolved boundaries may therefore be omitted. This avoids assigning highly uncertain boundaries, but the retained particles may not fully represent all primary particles within an aggregate.

\subsection{Post Processing}

Detection and mask post-processing were applied to suppress spurious predictions and prepare the outputs for morphological analysis and performance evaluation.

\subsubsection{Detection Filtering and Box Consolidation}

YOLO detections with confidence scores below the selected threshold were removed before the corresponding regions were passed to CarboSAM. Lower confidence thresholds retain less-obvious particles but can increase false detections arising from background structures and imaging artefacts. Conversely, higher thresholds suppress uncertain detections at the potential cost of reduced recall. YOLO input image size also affects detection performance by determining the level of image detail available to the model.

The confidence threshold and input image size were jointly assessed by sweeping both parameters on the validation data, as shown in Figure~\ref{fig:iou_heatmap}. Segmentation IoU was used as a quantitative criterion for parameter selection because it measures agreement with the reference masks. However, IoU alone does not capture all aspects of performance, including bias in downstream morphological measurements and uncertainty in the reference annotations. A confidence threshold of 0.1 and a YOLO input image size of 768 pixels, which yielded the highest validation IoU among the tested configurations, were selected and fixed before evaluation on the test data. 

In some images, YOLO produced multiple overlapping bounding boxes for a single soot aggregate. Conventional non-maximum suppression retains the highest-confidence detection and discards lower-confidence overlapping boxes~\cite{Hosang2017NMS}. This approach was not used because the highest-confidence box did not necessarily enclose the complete aggregate. Instead, class-aware non-maximum merging was applied to the retained aggregate detections~\cite{Tureckova2022NMM,Akyon2022SAHI}. Detections of the same class exceeding the specified overlap threshold were grouped and replaced by the minimum axis-aligned bounding box enclosing all boxes in the group. The highest confidence score within each group was retained for the merged detection. This approach consolidated duplicate detections while preserving the full spatial extent of large or elongated soot aggregates.

\subsubsection{Combined CarboSAMY-agg and CarboSAMY-pp: Primary Particle Assignment}

A TEM image may contain multiple aggregates, so the primary particles extracted by CarboSAMY-pp must be associated with their corresponding aggregates to calculate aggregate-specific size statistics. A combined workflow was made by utilizing the aggregate masks produced by CarboSAMY-agg and the individual primary-particle masks produced by CarboSAMY-pp to establish these associations.

First, primary-particle detections are restricted to candidates whose bounding-box centers lie within an aggregate mask, reducing detections associated with the surrounding background; this is particularly useful for highly complicated backgrounds like images with lacey carbon grids. After primary-particle segmentation, the overlap between each primary-particle mask and each aggregate mask is calculated. The primary particle is assigned to the aggregate with the greatest overlap, provided that at least 25\% of its segmented area lies within that aggregate. Particles that do not satisfy this criterion are recorded as unassigned and excluded from aggregate-specific size statistics. 

Each assigned primary particle retains an identifier linking it to its parent aggregate. This allows primary-particle counts, mean diameters, and size distributions to be calculated separately for each aggregate, while preserving the aggregate's predicted particle class and confidence score. Individual primary-particle masks are retained separately so that overlapping primary particles can be measured independently.

\subsection{Evaluation Metrics}

The performance of CarboSAMY was evaluated using metrics appropriate to the output of each workflow. For segmentation-based evaluation, predicted masks were compared with reference masks representing the best available estimate of the particle boundaries. These reference masks are treated as ground truth for model evaluation, although they do not necessarily represent an exact or unique segmentation because particle boundaries in TEM images can be ambiguous. Reference masks may be obtained through direct manual segmentation or semi-automated approaches such as the slider method~\cite{Dastanpour2016}.

CarboSAMY-agg was evaluated at the pixel level using three common metrics. \emph{Precision} measures the fraction of predicted particle pixels that agree with the reference mask: 

\begin{equation}
\mathrm{Precision}
=
\frac{\mathrm{TP}}
{\mathrm{TP}+\mathrm{FP}}
\label{eq:detection_precision}
\end{equation}

\noindent where \(\mathrm{TP}\) is the true-positive and \(\mathrm{FP}\) is the false-positive pixels \cite{Everingham2010VOC,Lin2014COCO}. \emph{Recall} measures the fraction of reference particle pixels recovered by the model

\begin{equation}
\mathrm{Recall}
=
\frac{\mathrm{TP}}
{\mathrm{TP}+\mathrm{FN}}
\label{eq:detection_recall}
\end{equation}

\noindent where FN represents false-negative pixels. Finally, \emph{intersection-over-union} (IoU) measures the spatial overlap between the predicted and reference masks:

\begin{equation}
\mathrm{IoU}
=
\frac{\mathrm{TP}}
{\mathrm{TP}+\mathrm{FP}+\mathrm{FN}}
\label{eq:segmentation_iou}
\end{equation}

\noindent where \(\mathrm{TP}\), \(\mathrm{FP}\), and \(\mathrm{FN}\) represent true-positive, false-positive, and false-negative pixels, respectively~\cite{Everingham2010VOC,Lin2014COCO}. Using the same reference masks and evaluation metrics allows CarboSAMY-agg to be compared directly with other aggregate-segmentation methods.

Primary-particle sizing was evaluated by comparing the aggregate-level mean primary-particle diameter estimated by CarboSAMY-pp with manual measurements and established methods, including PCM~\cite{Dastanpour2016}, EDM--SBS~\cite{Bescond2014}, CHT~\cite{Grishin2012}, and SAGE~\cite{Day2025SAGE}. Manual measurements from two analysts were used as references because no automated method can be assumed to provide exact ground truth. Comparing the two analysts also provided an estimate of the variability associated with subjective identification of overlapping primary particles.

For each method, the difference relative to the manual measurement was calculated as

\begin{equation}
    \Delta d_{\mathrm{pp}}
    =
    d_{\mathrm{pp,method}}
    -
    d_{\mathrm{pp,manual}},
    \label{eq:dpp_difference}
\end{equation}

\noindent and the relative difference was calculated as

\begin{equation}
    \delta d_{\mathrm{pp}}
    =
    \frac{
        d_{\mathrm{pp,method}}
        -
        d_{\mathrm{pp,manual}}
    }{
        d_{\mathrm{pp,manual}}
    }.
    \label{eq:dpp_relative_difference}
\end{equation}

\noindent The mean relative difference was used to assess systematic bias, while its standard deviation described the variability in agreement across aggregates. The distributions of the resulting primary-particle diameters were also compared to determine whether CarboSAMY produced measurements consistent with the manual and established methods.
\section{Results and Discussion}

\subsection{Detection and Classification}
\label{sec:yolo_results}

In this work, the medium, large, and extra-large variants of YOLO26 were evaluated. Larger models generally have greater representational capacity but require more computational resources and do not necessarily yield better performance on a given dataset. A detailed comparison of YOLO26 model variants is provided in~\cite{Jocher2026YOLO26}.

Figure~\ref{fig:yolo_training_metrics} summarizes the training results reported by the Ultralytics platform. Among the three tested models, YOLO26l achieved the highest values across the evaluated metrics. In contrast, increasing the model size from large to extra-large did not improve performance, suggesting that YOLO26x may have been more difficult to optimize for the available labelled TEM dataset. YOLO26l was therefore selected for all subsequent workflows because it provided the best balance between detection performance and computational cost. 

Following model selection, the trained YOLO26l model was independently evaluated on 42 unseen TEM images containing 119 manually identified particles. The resulting detection and classification performance is summarized in Table~\ref{tab:yolo_independent_test}.

\begin{table}[htbp]
    \centering
    \caption{YOLO26l detection performance on 42 unseen TEM images containing 119 manually identified particles. Incorrect class assignments indicate detections that matched a manually identified particle spatially but were assigned the wrong particle class. Incorrect bounding-box sizes indicate spatially matched detections with bounding boxes that did not adequately represent the manually annotated particle extent.}
    \label{tab:yolo_independent_test}
    \begin{tabular}{lr}
        \toprule
        Metric & Result \\
        \midrule
        True positives                         & 118 \\
        False positives                        & 7 \\
        False negatives                        & 1 \\
        Precision                              & 94.4\% \\
        Recall                                 & 99.2\% \\
        Incorrect class assignments            & 11 (9.3\%) \\
        Incorrect bounding-box sizes           & 6 (5.1\%) \\
        \bottomrule
    \end{tabular}
\end{table}

The results are promising, with YOLO26l achieving precision and recall values of 94.4\% and 99.2\%, respectively. The high recall indicates that the model detected nearly all manually identified particles, thereby minimizing the likelihood of particles being missed during automated analysis. The slightly lower precision shows that most detections were correct, although a small number of false positives remained. 

Incorrect class assignments occurred for 9.3\% of detected particles, meaning that 90.7\% were assigned the correct particle class. Misclassified particles generally had lower confidence scores, so these scores can help prioritize uncertain predictions for manual review. Particle-type distributions and downstream morphology results can also be recalculated after excluding low-confidence predictions to assess the effect of classification uncertainty. The scores indicate relative model confidence but should not be interpreted as exact probabilities that a classification is correct.

Incorrect bounding-box sizes occurred for 5.1\% of the detected particles, although these errors did not necessarily result in segmentation failure. Moderately oversized boxes are generally less detrimental because they provide CarboSAM with additional spatial context, allowing the complete aggregate to remain visible while still requiring fewer prompts than a dense point-prompt strategy. Undersized boxes are more problematic because they may exclude portions of an aggregate and produce incomplete segmentations. To reduce this risk, each predicted bounding box was expanded by a consistent padding fraction during YOLO post-processing before being passed to CarboSAM.

% ---------------------------------------------------------
\subsection{Aggregate-level Segmentation}
\label{sec:segmentation}

In aggregate-level semantic segmentation, two newly developed deep-learning approaches were evaluated: CarboSAM model and the CarboSAMY-agg workflow. CarboSAM uses the same segmentation architecture as CarboSAMY-agg but does not rely on YOLO-generated bounding-box prompts. Instead, segmentation is guided by a grid of point prompts distributed across the full TEM image, as shown in Figure~\ref{fig:CarboSAMY_architecture}. We compared these two deep-learning approaches to k-means and Carboseg. All four methods were evaluated on the same set of 60 previously unseen TEM images, with reference masks generated using the semi-automated slider method. The quantitative comparison was performed on conventional TEM images with relatively uniform backgrounds and clearly identifiable soot aggregates. These images provide a controlled basis for comparing the segmentation performance of CarboSAMY-agg, CarboSAM, k-means, and Carboseg.

\begin{table}[htbp]
\centering
\caption{Aggregate-level segmentation performance of k-means, Carboseg,
CarboSAM, and CarboSAMY-agg on 60 unseen TEM images. ``No. of
aggs.'' denotes the total number of aggregates detected by each method,
whereas ``Added aggs.'' and ``Removed aggs.'' denote aggregates included
or excluded relative to the reference masks.}
\label{tab:segmentation_workflow_comparison}

\small
\setlength{\tabcolsep}{3pt}
\begin{tabular}{@{}p{2.65cm}ccccccc@{}}
\toprule
Workflow
& Mean IoU
& Median IoU
& Precision
& Recall
& No. of aggs.
& Added aggs.
& Removed aggs. \\
\midrule
Slider (ground truth)
& -- & -- & -- & -- & 153 & -- & -- \\
k-means& 73.5\% & 90.21\% & 78.64\% & 94.18\% & 270 & 123 & 6 \\
Carboseg& 93.7\% & 94.3\% & 95.9\% & 97.7\% & 196 & 46 & 3 \\
CarboSAM& 92.63\% & 93.74\% & 97.2\% & 94.2\% & 161 & 15 & 7 \\
CarboSAMY-agg& 93.00\% & 93.92\% & 96.1\% & 96.7\% & 183 & 34 & 4 \\
\bottomrule
\end{tabular}
\end{table}

As shown in Table~\ref{tab:segmentation_workflow_comparison}, Carboseg achieved the highest mean IoU, median IoU, and recall, at 93.7\%, 94.3\%, and 97.7\%, respectively. Its comparatively lower precision indicates a greater tendency to include regions outside the reference masks. CarboSAM and CarboSAMY-agg exhibited similar overall performance. CarboSAMY-agg achieved higher mean IoU and recall, whereas CarboSAM attained the highest precision, at 97.2\%. In contrast, the mean performance of k-means was substantially reduced by several images for which the method produced poor segmentations. Overall, Carboseg performed best under conventional imaging conditions characterized by a relatively uniform background, well-defined soot aggregates, and minimal interference from other particle types or imaging artefacts.

The difference between CarboSAM and CarboSAMY-agg is consistent with how the two methods identify candidate particle regions. CarboSAM uses a spatial grid of point prompts and is comparatively conservative. Regions that are insufficiently distinct or that fall between effective prompt locations may not be segmented. This behaviour helps maintain high precision but can reduce recall. CarboSAMY-agg instead uses YOLO to identify likely particle regions and generate bounding-box prompts for CarboSAM. Consequently, particles that might be missed by the stand-alone point-prompt strategy can still be presented to CarboSAM for segmentation, increasing aggregate retention and recall.

\begin{figure}[t]
    \centering
    \includegraphics[width=\textwidth]{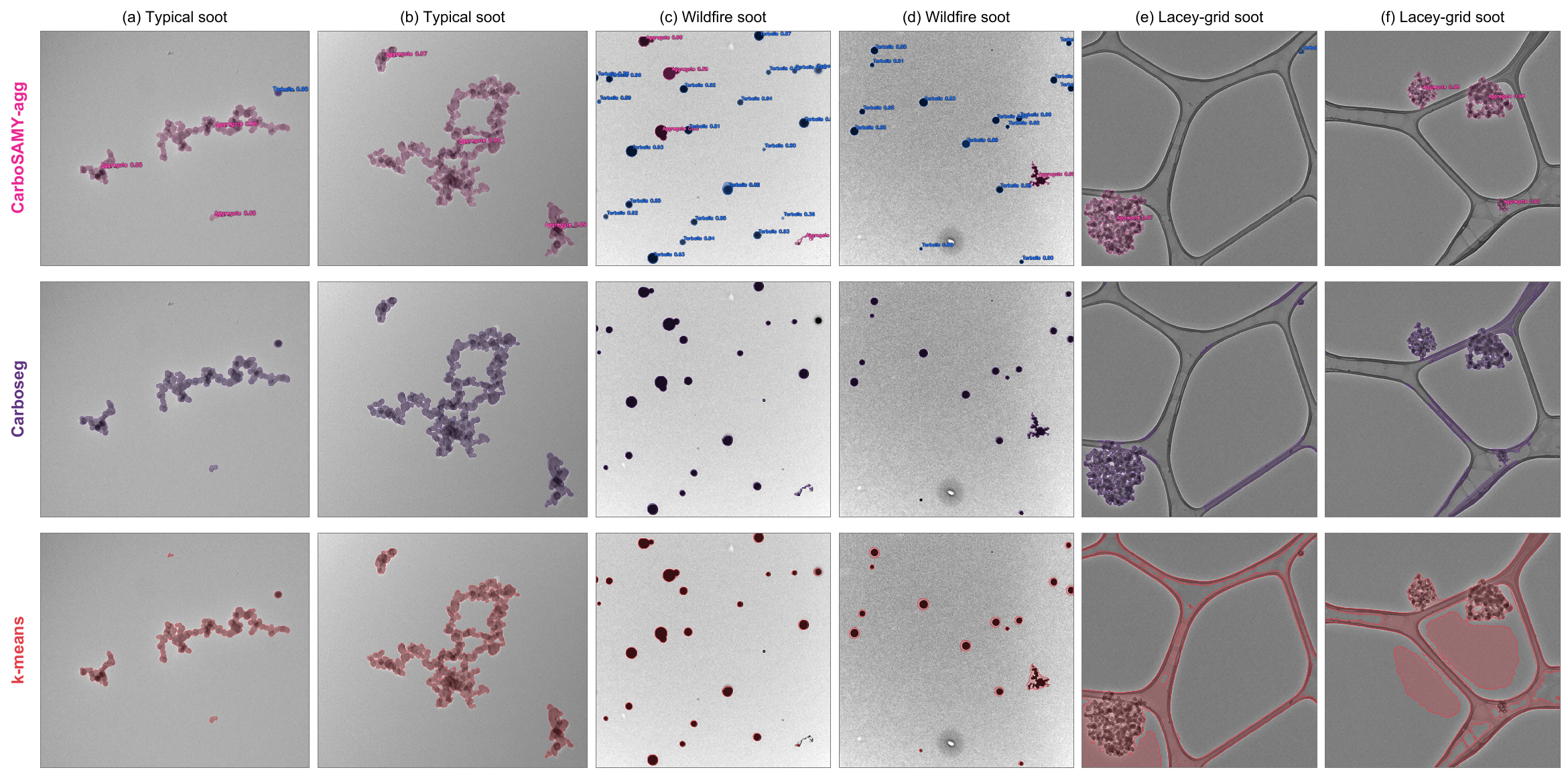}
    \caption{Comparison of segmentation results from CarboSAMY-agg, Carboseg, and k-means for representative TEM images of (a, b) typical soot, (c, d) wildfire soot, and (e, f) soot on lacey carbon grids. Colored overlays indicate the segmented regions for each method.}
    \label{fig:segmentation_comparison}
\end{figure}

An important advantage of CarboSAMY-agg is not fully captured by the segmentation metrics in Table~\ref{tab:segmentation_workflow_comparison}. Figure~\ref{fig:segmentation_comparison} compares CarboSAMY-agg, Carboseg, and k-means across several TEM image types. Although all three methods identify soot aggregates in the conventional images, Carboseg and k-means incorrectly segment portions of the lacey carbon support as particles in the examples shown. CarboSAMY-agg more effectively distinguishes the soot aggregates from the grid background. In the wildfire images, CarboSAMY-agg also differentiates tar balls from soot aggregates, providing class information that Carboseg and k-means do not supply. This distinction allows tar balls to be retained for particle-type analysis or excluded from soot-specific morphology measurements. Consequently, some detections counted as false positives against the soot-only reference masks may represent genuine particles belonging to another class. By combining segmentation with classification, CarboSAMY-agg supports more selective analysis of heterogeneous samples.

\begin{figure}[htbp]
    \centering
    \includegraphics[width=0.75\textwidth]{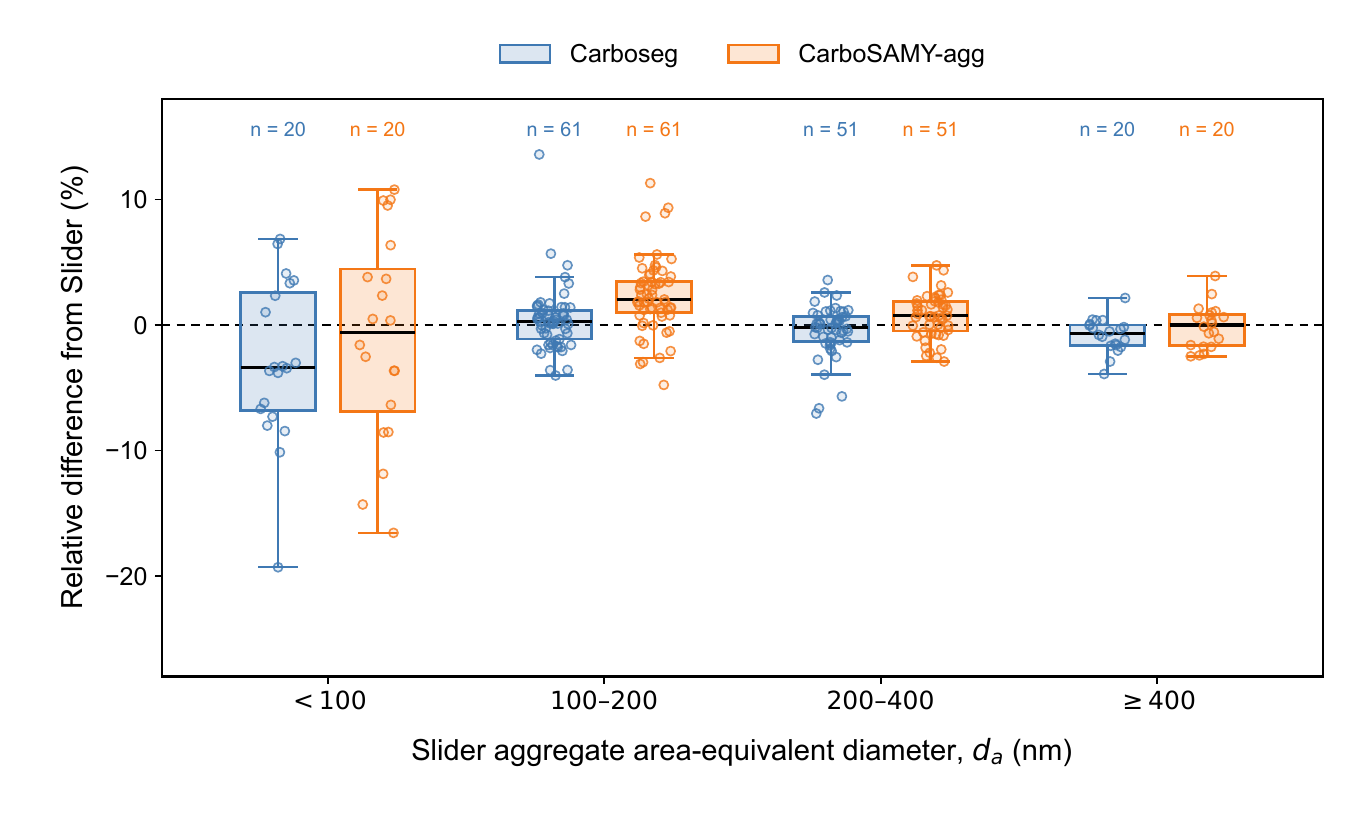}
    \caption{Relative differences in aggregate area-equivalent diameter between Carboseg or CarboSAMY-agg and the Slider reference, grouped by reference diameter, \(d_a\). Relative differences were calculated as \(100(d_{a,\mathrm{model}}-d_{a,\mathrm{Slider}})/d_{a,\mathrm{Slider}}\). Both methods were evaluated on the same 152 matched aggregates. Boxes span the interquartile range, black horizontal lines indicate medians, and whiskers extend to the most extreme values within 1.5 interquartile ranges of the box. Points represent individual aggregates.}
    \label{fig:seg_parity}
\end{figure}

IoU measures the spatial overlap between predicted and reference masks and is useful for evaluating segmentation performance. However, for the present application, accurate measurement of particle projected area diameter is more important than perfect pixel-level agreement. For example, a predicted mask with the same area as the reference mask but a slight positional offset would yield the same projected area diameter despite having an IoU below 100\%. Figure~\ref{fig:seg_parity} compares the relative differences in aggregate area-equivalent diameter between CarboSAMY-agg or Carboseg and the Slider reference, grouped by reference diameter. 

Both methods showed substantially greater variability in relative diameter differences for aggregates smaller than 100~nm. Within this size range, CarboSAMY-agg had a median difference closer to zero, although its interquartile range was wider than that of Carboseg. For alrger aggregates, the relative differences were generally more concentrated near zero, with CarboSAMY-agg showing a modest positive shift in the 100--200~nm range. The larger relative discrepancies for smaller aggregates also partly reflect the greater percentage effect of a given absolute diameter difference at smaller sizes. Alongside its sizing performance, CarboSAMY-agg provides particle-class information, allowing selection of specific particle types for downstream morphological analysis.

\subsubsection{Effect of Detection Guidance}

Beyond particle classification, detection guidance becomes particularly valuable for TEM images with complex or non-uniform backgrounds, such as lacey and holey carbon grids. In these cases, YOLO provides an additional layer of spatial filtering by identifying likely particle-containing regions before segmentation. This reduces the likelihood that CarboSAM interprets background structures as particle regions. Although CarboSAM was also trained using lacey-grid images, its performance on previously unseen grid structures remained less reliable than on conventional TEM backgrounds.

The YOLO-guided workflow also reduces the effective search area presented to CarboSAM. Instead of applying prompt-based segmentation throughout the entire image, CarboSAMY-agg restricts CarboSAM to candidate regions identified by YOLO. This approach can improve computational efficiency and reduce segmentation errors caused by background features. However, any aggregate missed during YOLO detection cannot subsequently be recovered by CarboSAM. To reduce this risk, CarboSAMY-agg uses a relatively low YOLO confidence threshold and applies post-processing methods such as non-maximum merging (NMM)~\cite{Tureckova2022NMM,Akyon2022SAHI}, which retains more candidate aggregates while consolidating overlapping detections.

Figure~\ref{fig:segmentation_comparison}e and Figure~\ref{fig:segmentation_comparison}f demonstrate the application of CarboSAMY-agg to challenging TEM images containing the irregular background and contrast variations associated with lacey carbon grids. The corresponding quantitative results for 60 previously unseen lacey-grid images are summarized in Table~\ref{tab:SAMY-seg_lacey_results}.

CarboSAMY-agg achieved a median IoU of 90.87\% on the lacey-grid images, demonstrating strong segmentation performance despite the more complex background. The mean IoU was slightly lower at 88.93\%, indicating that a small number of lower-performing images reduced the overall average. The model also achieved precision and recall values of 94.53\% and 92.93\%, respectively. Its higher precision than recall, together with 2 added aggregates and 14 removed aggregates, indicates that the workflow was more likely to miss an aggregate than to introduce an additional detection. This conservative behaviour limits false-positive segmentations but suggests that aggregate detection remains the primary opportunity for improvement on lacey carbon grid images.

\begin{table}[htbp]
\centering
\caption{Aggregate-level segmentation performance of CarboSAMY-agg on 60 lacey-grid TEM images. The model predictions were evaluated against manually generated reference masks.}
\label{tab:SAMY-seg_lacey_results}

\small
\setlength{\tabcolsep}{4pt}
\begin{tabular}{@{}lcccccc@{}}
\toprule
Workflow
& Mean IoU
& Median IoU
& Precision
& Recall
& No. of aggs.
& Added/removed \\
\midrule
Manual reference
& -- & -- & -- & -- & 127 & -- \\
CarboSAMY-agg
& 88.93\%
& 90.87\%
& 94.53\%
& 92.93\%
& 115
& 2/14 \\
\bottomrule
\end{tabular}
\end{table}

% ---------------------------------------------------------
\subsection{Primary-Particle Extraction and Sizing}
\label{sec:primary_particle_results}

Primary-particle analysis methods can be broadly divided into two categories. Methods such as PCM~\cite{Dastanpour2016} and EDM-SBS~\cite{Bescond2014} estimate characteristic primary-particle size from aggregate-level masks, whereas methods such as CHT~\cite{Grishin2012}, SAGE~\cite{Day2025SAGE}, and CarboSAMY-pp directly identify individual primary particles.

Unlike aggregate-level segmentation, these methods cannot be evaluated reliably using mask-based metrics such as IoU alone. For primary-particle sizing, the number and identity of the detected particles may differ between methods while still producing an unbiased estimate of the characteristic primary-particle size. A method may therefore achieve a useful aggregate-level size estimate even if it does not identify exactly the same particles as a reference segmentation. For this reason, the primary-particle methods were evaluated by comparing their aggregate-level mean primary-particle diameters with manual measurements.

The manual reference measurements were obtained by independently identifying visible primary particles in ImageJ~\cite{schneider2012imagej} and fitting ellipses to their projected boundaries. The resulting particle diameters were then summarized for each aggregate using the mean primary-particle diameter. Because manual interpretation is itself subject to analyst variability, two new sets of manual measurements were used to establish the level of disagreement between human analysts before evaluating the automated methods.

\subsubsection{Variability Between Manual Analyzers}

\begin{figure}[htbp]
    \centering
    \includegraphics[width=0.75\textwidth]{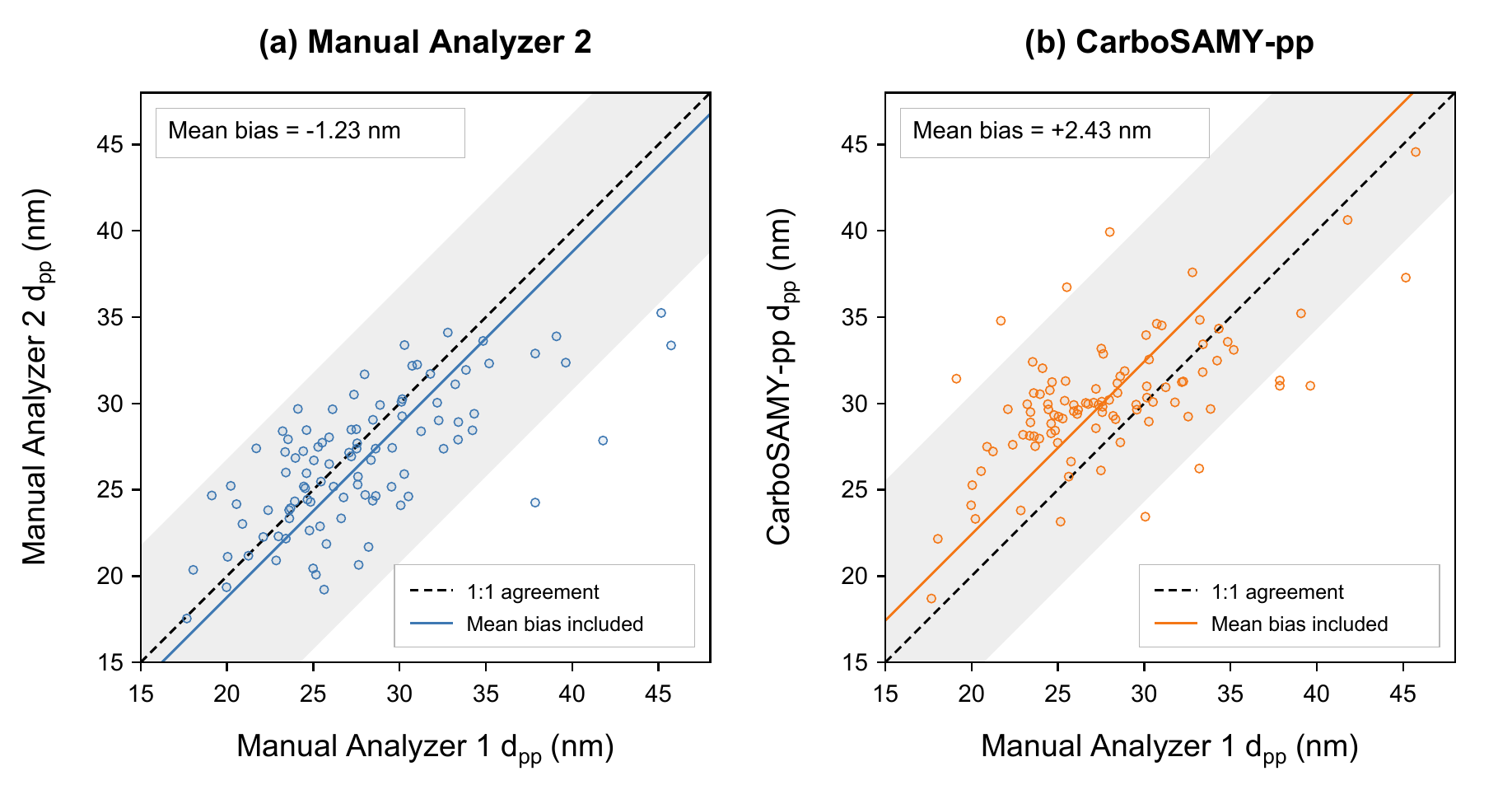}
    \caption{Comparison of mean primary-particle diameter measurements relative to Manual Analyzer~1: (a) measurements from an independent manual analyzer and (b) estimates from CarboSAMY-pp. Each point represents one aggregate, and the dashed lines indicate ideal one-to-one agreement. The shaded regions represent the corresponding 95\% limits of agreement around the one-to-one line.}
    \label{fig:pp_parity}
\end{figure}

Manual analysis is inherently subject to interpretation by the analyst, particularly when primary particles overlap or have poorly resolved boundaries. To quantify this variability, the same set of soot aggregates was independently analyzed by two manual analysts using the procedure described above. 
Figure~\ref{fig:pp_parity} a) compares the mean primary-particle diameters obtained by the two analysts. The average difference was approximately -1.23~nm, corresponding to a mean relative bias of approximately -2.8\%. Although the overall bias was relatively small, substantially larger differences occurred for individual aggregates, with maximum absolute relative difference of 39.4\%. This level of inter-analyst variability is consistent with the results of Bourrous et al.~\cite{Bourrous2018SemiAutomatic}, who found that count-median primary-particle diameters measured by two operators generally agreed within approximately $\pm 20\%$~\cite{Bourrous2018SemiAutomatic}. Their comparison was performed using sample-level median diameters, whereas this work was made for individual aggregates. The numerical differences are therefore not directly equivalent, but both results show that manual measurements can agree on average while differing substantially for individual measurements. Manual measurements should therefore not be treated as an absolutely correct answer.

Inspection of the annotated images showed that much of this variability arose from differences in how partially overlapping or poorly resolved primary particles were interpreted. One analyst generally identified a larger number of smaller primary particles, including partially obscured particles, whereas the other more frequently represented the same regions using fewer, larger circles. As a result, two analysts could obtain similar mean primary-particle diameters despite selecting different individual particles, while ambiguous aggregates could produce substantially different mean values depending on how overlapping structures were partitioned.

The magnitude of disagreement also decreased with increasing aggregate area-equivalent diameter in the present dataset, as shown in Figure~\ref{fig:manualdifference}. A significant negative Spearman correlation was observed between aggregate diameter and absolute relative disagreement ($\rho=-0.301$, $p=0.0026$). Aggregate size itself should not necessarily be interpreted as the direct cause of this trend. Rather, the largest discrepancies tended to occur when the two analysts selected different sets of primary particles or interpreted overlapping structures differently. In smaller aggregates, a small number of such differences can have a larger influence on the aggregate-level mean, whereas differences in larger aggregates may be partially averaged over a greater number of measured particles.

Despite this variability, the manual measurements provide a useful reference for evaluating automated methods. The disagreement between the two analysts establishes a practical baseline for the uncertainty associated with manual primary-particle sizing, allowing deviations from automated methods to be interpreted relative to the variability already present between independent human analyses.

\subsubsection{Model Evaluation}
To benchmark the aggregate-level primary-particle sizing performance of CarboSAMY-pp, a fixed set of soot TEM images was analyzed using PCM~\cite{Dastanpour2016}, EDM-SBS~\cite{Bescond2014}, CHT~\cite{Grishin2012}, SAGE~\cite{Day2025SAGE}, and CarboSAMY-pp. PCM and EDM-SBS require a binary aggregate mask as input. Therefore, manually segmented masks produced in ImageJ were supplied to these methods. This isolates differences associated with the primary-particle sizing methods from errors that could otherwise arise during aggregate segmentation~\cite{Sipkens2021}.

\begin{figure}[t]
    \centering
    \includegraphics[width=0.85\textwidth]{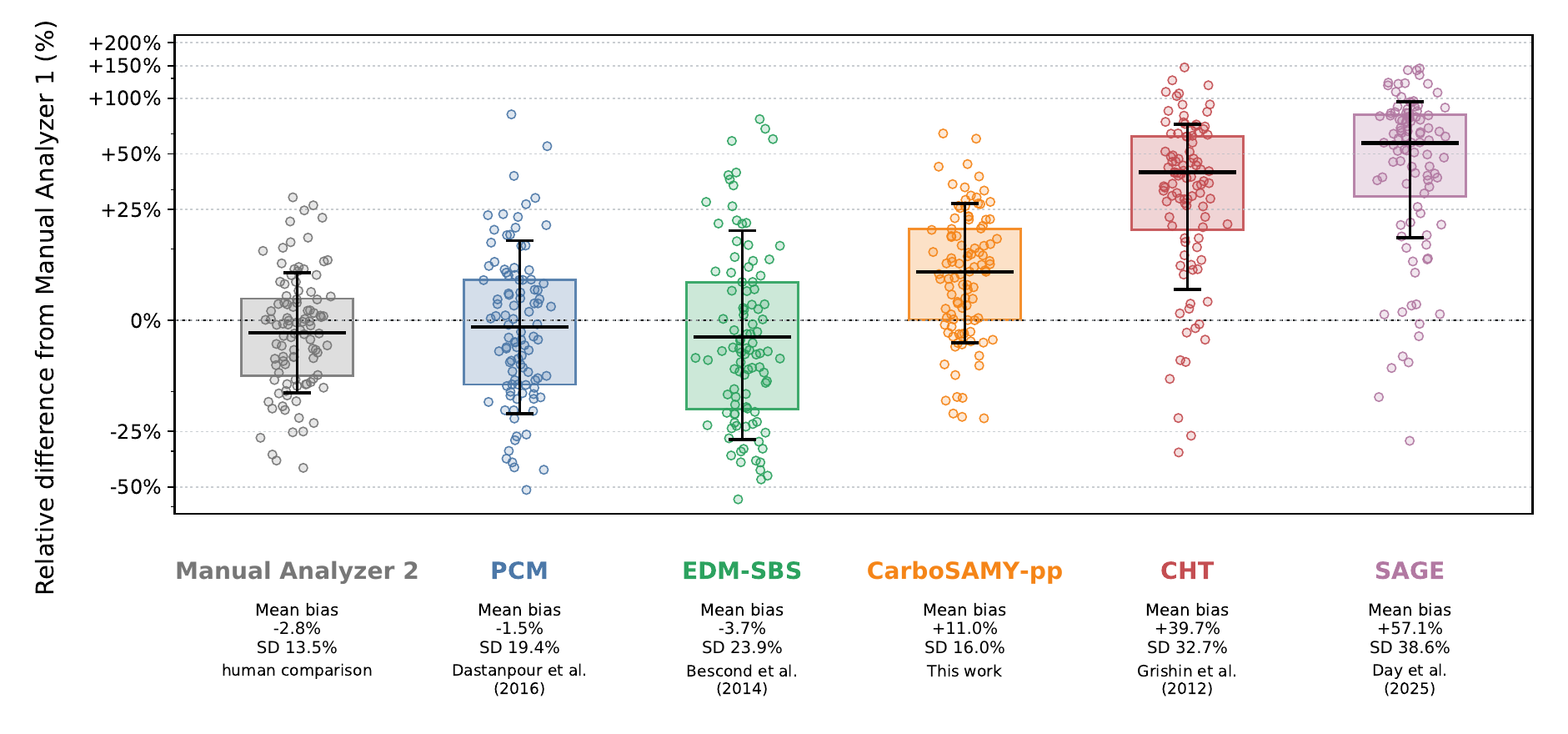}
    \caption{Relative difference in aggregate-level mean primary-particle diameter between each method and Manual Analyzer~1 for the same set of aggregates. Each point represents one aggregate. Black horizontal bars and whiskers show the mean relative difference $\pm$ one standard deviation, and the dotted line marks zero difference.}
    \label{fig:pp_comparison}
\end{figure}

Figure~\ref{fig:pp_comparison} compares the aggregate-level mean primary-particle diameter estimates obtained using each method with those measured by Manual Analyzer~1. Relative differences were calculated using the Manual Analyzer~1 measurements as the denominator. The disagreement between the two manual analysts provides a practical reference for interpreting the automated results. Manual Analyzer~2 exhibited a mean relative bias of \(-2.8\%\) and a standard deviation of \(13.5\%\), demonstrating that appreciable variability can arise even between independent manual measurements.

Out of the tested methods, PCM and EDM-SBS produced the smallest systematic differences relative to Manual Analyzer~1, with mean biases of \(-1.5\%\) and \(-3.7\%\), respectively. Their corresponding standard deviations were \(19.4\%\) and \(23.9\%\). Although their mean biases were small, these methods should not be regarded as exact references because their results depend on their respective mathematical assumptions and on the supplied aggregate masks. The test images primarily contained soot aggregates with open, elongated morphologies. PCM and EDM-SBS perform less well on compact, collapsed aggregates~\cite{Sapkota2026}.

CarboSAMY-pp exhibited a positive mean bias of \(11.0\%\), indicating a tendency to estimate larger primary-particle diameters than Manual Analyzer~1. Its standard deviation was \(16.0\%\), the lowest among the automated methods shown, although higher than the \(13.5\%\) disagreement between the manual analysts. Thus, the relative differences for CarboSAMY-pp showed less variability across aggregates than those of the other automated methods, despite a systematic shift toward larger diameters. In contrast, CHT and SAGE exhibited substantially larger mean biases of \(39.7\%\) and \(57.1\%\), respectively, along with greater variability, with standard deviations of \(32.7\%\) and \(38.6\%\), respectively.

\begin{figure}[t]
\centering
\includegraphics[width=0.85\textwidth]{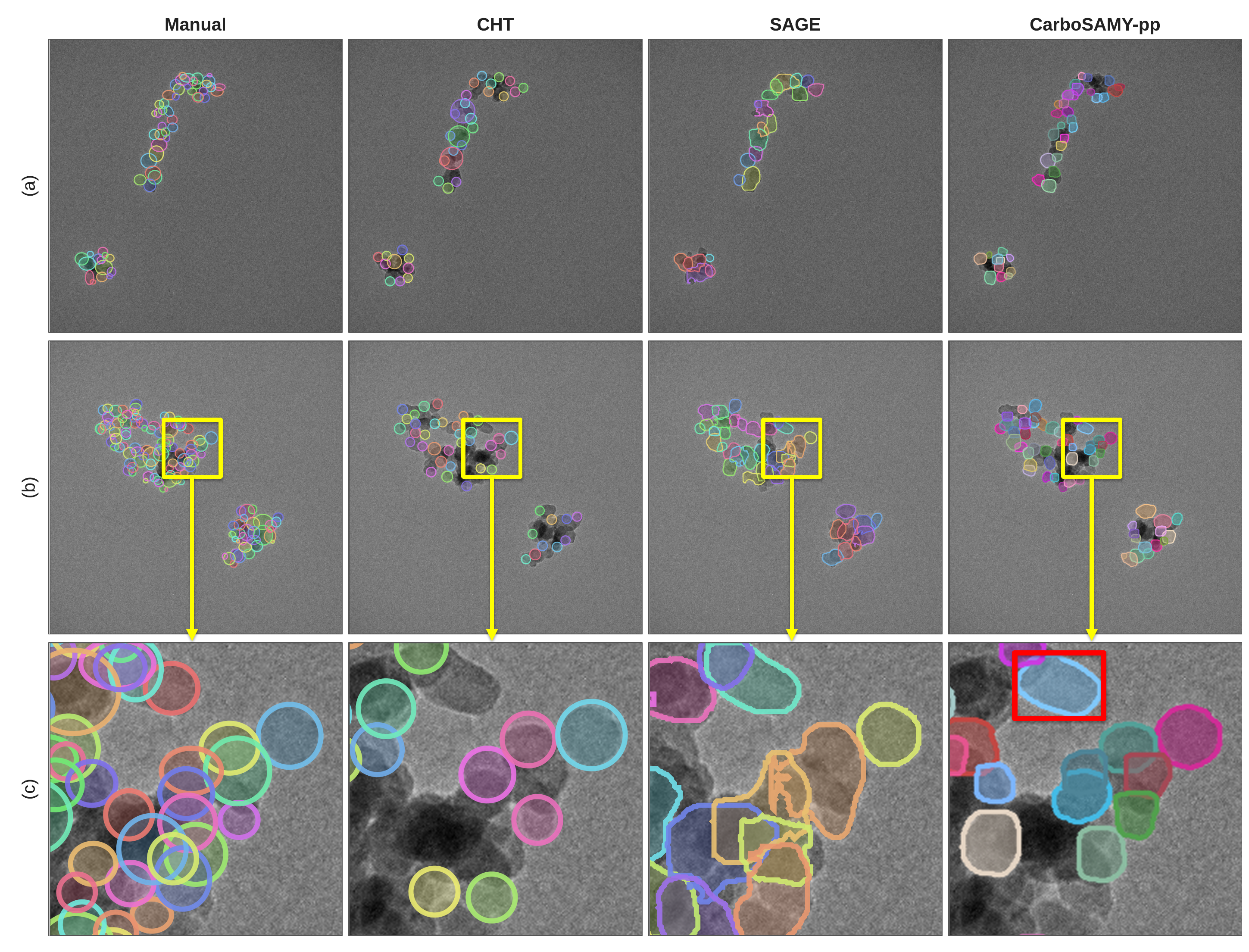}
\caption{Comparison of primary-particle detections obtained by manual analysis, CHT, SAGE, and CarboSAMY-pp for two example TEM images (rows a and b). Row (c) shows a magnified view of the boxed region in (b). Coloured outlines represent individually identified primary particles. Primary particle colours are arbitrarily determined and only act to distinguish neighbouring particles.}
\label{fig:pp-method-comparison}
\end{figure}

A major advantage of the CHT, SAGE, and CarboSAMY-pp methods is their ability to identify individual primary particles, as illustrated in Figure~\ref{fig:pp-method-comparison}. In contrast, PCM and EDM-SBS estimate a characteristic primary-particle diameter from an aggregate-level binary mask using mathematical or statistical relationships without explicitly extracting individual particles. Direct extraction therefore provides information beyond an aggregate-level mean and enables the particle-level size distribution to be examined, something critical to understanding hybrid aggregates~\cite{Nikookar2025PostFlame}.

The example in Figure~\ref{fig:pp-method-comparison} illustrates several qualitative differences among the extraction methods compared against manual primary particle extraction. Because CHT represents primary particles using circular detections, its results may not conform closely to particles with irregular or only partially resolved boundaries. SAGE more closely follows the projected particle boundaries, but some adjacent or overlapping particles appear to be merged into a single detection. Such merging by SAGE would increase the measured particle area and contribute to the observed positive bias. Note that this is not necessarily a flaw in SAGE's architecture but rather a consequence of how that model was trained, as this feature was present in some of the manual sizing of real aggregates (see Figure S2 in \cite{Day2025SAGE}). The larger sizing from SAGE is also consistent with the EDM-watershed method to which those authors compared their results and which produces larger primary particle sizes due to merging \cite{Sipkens2021}. 

CarboSAMY-pp adopts a more selective approach by detecting and segmenting primary particles whose projected boundaries are sufficiently distinguishable. This reduces the likelihood of generating unreliable masks for strongly overlapping or poorly resolved particles. However, the resulting measurements may not represent an unbiased sample of all primary particles within an aggregate. In particular, preferential detection of larger or more clearly resolved particles could shift the measured size distribution toward larger diameters. A second contributor is under-segmentation of touching particles. The red box in Figure~\ref{fig:pp-method-comparison}c highlights a case where CarboSAMY-pp merges two adjacent primary particles into a single mask, which increases the apparent particle diameter. Both effects are consistent with the positive bias of CarboSAMY-pp relative to the manual reference.

\begin{figure}[t]
    \centering
    \includegraphics[width=0.75\textwidth]
    {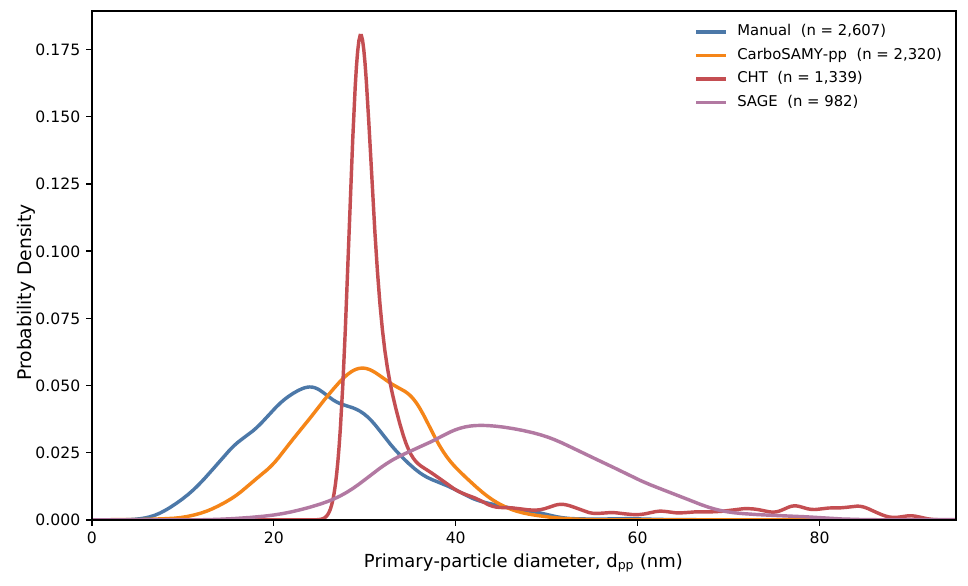}
    \caption{Kernel density estimates of the primary-particle diameter distributions, \(d_{pp}\), obtained from manual measurements, CarboSAMY-pp, CHT, and SAGE. The number of primary particles included for each method is shown in the legend.}
    \label{fig:primary_particle_pdf}
\end{figure}

The particle-level diameter distributions provide an additional means of examining potential detection bias. Figure~\ref{fig:primary_particle_pdf} compares kernel density estimates of the primary-particle diameters obtained from manual measurements, CarboSAMY-pp, CHT, and SAGE. The CarboSAMY-pp distribution follows the general shape of the manual distribution but is shifted toward larger diameters, consistent with its positive aggregate-level bias. CHT produces a sharply concentrated peak, whereas SAGE produces a broader distribution shifted farther toward larger diameters. The latter is consistent with the apparent merging of adjacent particles in Figure~\ref{fig:pp-method-comparison}, although the distributions alone cannot establish the cause of these differences. These results demonstrate the additional information available from individual primary-particle measurements beyond aggregate-level mean diameters.
\section{Conclusions}

This work introduced CarboSAM with YOLO-guiding (CarboSAMY), a two-stage deep-learning framework for detecting, classifying, segmenting, and characterizing carbonaceous particles in TEM images in a single pipeline. The framework was implemented at two levels. CarboSAMY-agg performs aggregate-level segmentation, while CarboSAMY-pp directly extracts individual primary particles. By combining YOLO-based localization and classification with CarboSAM segmentation, the proposed framework provides both pixel-level particle masks and object-level class information within a unified workflow.

%The YOLO detector achieved a precision of 94.4\% and a recall of 99.2\% on previously unseen TEM images, demonstrating reliable localization of particle-containing regions. At the aggregate level, CarboSAMY-agg achieved a mean IoU of 93.0\%, a median IoU of 93.9\%, a precision of 96.1\%, and a recall of 96.7\% on conventional soot TEM images. For standard images of soot on carbon films, CarboSAMY-agg segmentation performance was comparable to Carboseg and CarboSAM, while providing the additional capability to associate each segmented region with a predicted particle class. On the more challenging lacey-grid dataset, CarboSAMY-agg achieved a mean IoU of 88.93\% and a median IoU of 90.87\%, with precision and recall values of 94.53\% and 92.93\%, respectively. These results demonstrate that YOLO-guided segmentation remains effective in the presence of non-uniform backgrounds and strong grid-related contrast, although missed detections remain an important source of error.

The YOLO detector correctly identified aggregates and tarballs on uniform and lacey substrates approximately as accurately as a human microscopist.  Subsequently, the segmentation portion of carboSAMY was very nearly as accurate as carbosSEG for typical soot aggregates on uniform TEM substrates, and much more accurate for samples on lacey grids.  This can be attributed to the first YOLO step of identifying key image features such as tarballs, aggregates, and TEM-grid features.

The same two-stage workflow can successfully identify and size individual primary particles within aggregates.  carboSAMY-pp preduced average sizes about  \(+11.0\%\) higher than a manual microscopist or analysis models (PCM, EDM-SBS) tuned to provide average primary particle size.  This bias is likely the result of training with a "conservative" data set with very well-defined primary particles, and could be addressed with expanded, less conservative training.  However, the bias is already comparable to that of individual microscopists, and we expect carboSAMY-pp to be consistent.  Furthermore, carboSAMY-pp produces primary particle size distributions that are much more accurate than other codes that can size individual primary particles.

%At the primary-particle level, CarboSAMY-pp exhibited a mean relative bias of \(+11.0\%\) compared with manual measurements. Although this indicates a systematic tendency to estimate larger primary-particle diameters, the standard deviation of the relative differences was 16.0\%, which was comparable to the variability observed between independent manual analysts at 13.5\%. CarboSAMY-pp also produced substantially lower bias and variability than SAGE for the dataset examined. Unlike PCM and EDM-SBS, which estimate an aggregate-level characteristic diameter, CarboSAMY-pp directly extracts individual primary particles. This enables particle-level size distributions to be examined and retains information that cannot be obtained from an aggregate mean alone. The resulting CarboSAMY-pp distribution reproduced the general structure of the manually measured distribution, although it was shifted toward slightly larger diameters. 

In addition to its detection and segmentation performance, CarboSAMY substantially reduced the manual effort required for TEM analysis. Manual analysis of 56 images required approximately 20 hours, whereas the automated workflow processed the same images in 6 minutes and 16 seconds. This comparison excludes the one-time effort required to prepare training labels and train the models. Once trained, the models can be applied to additional images with substantially less manual intervention.

Although CarboSAMY was developed and evaluated for carbonaceous particles, the workflow is not inherently limited to soot or tar balls. Because CarboSAM is prompted by bounding boxes, it segments whatever object a detector localizes, and the underlying $\mu$SAM model was designed for general light- and electron-microscopy images~\cite{Archit2025MicroSAM}. Extending CarboSAMY to a new particle type therefore mainly requires retraining or fine-tuning the YOLO detector with the relevant classes, with additional fine-tuning of the segmentation model where the particle appearance differs substantially from the training data. For example, after a few hours setting up and training the YOLO detector on metal oxide welding fume images, carboSAMY yielded visually plausible aggregate and primary-particle segmentations. More broadly, combining detection, classification, and segmentation in a single workflow could support high-throughput TEM characterization of mixed-particle samples, including ambient, wildfire, aircraft-engine, and marine-engine emissions, where particle types must be separated before quantitative morphology metrics are reported. Quantitative validation for each new particle type, however, remains necessary before CarboSAMY results are used in place of manual analysis.

% I feel like most of this has been said above.  Maybe the main text can discuss strongly overlapping primaries earlier, but I don't think it is solid enough to be in the conclusions.  Several limitations remain. The performance of both implementations depends on the initial YOLO detections, and particles missed at this stage cannot be recovered by CarboSAM. Errors in class assignment or undersized bounding boxes may also propagate into the final segmentation. For CarboSAMY-pp, the deliberate emphasis on particles with clearly distinguishable projected boundaries may preferentially exclude smaller, strongly overlapping, or poorly resolved particles, contributing to the observed positive size bias. In addition, manual measurements contain non-negligible analyst-dependent uncertainty and therefore do not represent an absolute ground truth.

Future work should evaluate CarboSAMY using larger and more diverse datasets spanning different particle sources, imaging conditions, microscope systems, and support grids. Further improvements could focus on reducing missed detections, refining particle classification, optimizing bounding-box post-processing, and improving the detection of partially overlapping primary particles. The stability of the CarboSAMY-pp size bias should also be assessed using independent validation datasets before any calibration correction is applied. Overall, the results demonstrate that CarboSAMY provides a promising and flexible framework for automated TEM analysis, particularly when particle localization, segmentation, classification, and primary-particle extraction are required within the same workflow.

\section*{Acknowledgements}

The authors gratefully acknowledge Grace Kirchen and Elliot Damgaard for their assistance with manual annotation and preparation of the validation dataset. The authors would also like to acknowledge funding by Transport Canada and the NSERC Discovery Grant Program. 

\section*{CRediT authorship contribution statement}

Ethan T. Xiong: Methodology, Software, Validation, Formal analysis, Visualization, Writing -- Original Draft.

Nishan Sapkota: Conceptualization, Methodology, Supervision, Writing -- Review \& Editing.

James Tordiff: Data Collection, Writing - Review \& Editing.

Timothy A. Sipkens: Conceptualization, Methodology, Software, Supervision, Writing -- Review \& Editing.

Steven N. Rogak: Conceptualization, Supervision, Funding acquisition, Writing -- Review \& Editing.

\bibliographystyle{elsarticle-num}
\bibliography{references/references}
\section{Supplementary Information}

\setcounter{figure}{0}
\renewcommand{\thefigure}{S\arabic{figure}}

\setcounter{table}{0}
\renewcommand{\thetable}{S\arabic{table}}

\begin{table}[htbp]
\centering
\caption{Training configuration used for the evaluated YOLO26 models.}
\label{tab:yolo_training_configuration}
\begin{tabular}{ll}
\toprule
Parameter & Value \\
\midrule
Candidate model sizes & YOLO26m, YOLO26l, YOLO26x \\
Pretrained initialization & YOLO26 pretrained weights \\
Training image size & \(640 \times 640\) pixels \\
Training epochs & 100 \\
Training images & 243 \\
Validation images & 24 \\
Training hardware & NVIDIA RTX 5090 GPU \\
Selected model & YOLO26l \\
\bottomrule
\end{tabular}
\end{table}

\begin{table}[htbp]
\centering
\small
\setlength{\tabcolsep}{3pt}
\caption{TEM images used for training and validation of the CarboSAMY model
components, grouped by particle source, with the number of manual labels and
estimated time required to prepare each dataset. Images containing lacey
carbon support grids are reported separately within each dataset subtotal.}
\label{tab:training_dataset}
\begin{tabular}{lllrrrcc}
\toprule
Workflow & Base Model & Particle source & Train & Val. & Total
& Labels & \shortstack{Prep.\\time (h)} \\
\midrule
\multirow{4}{*}{CarboSAMY-agg}
& \multirow{4}{*}{YOLO}
& Wildfire/biomass       & 88 & 7 & 95 (35.6\%)
& \multirow{4}{*}{\shortstack{589 agg.\\836 tar ball}} & \multirow{4}{*}{$\sim$10} \\
& & Laboratory-generated  & 155 & 17 & 172 (64.4\%) & & \\
& & \textbf{Subtotal}     & 243 & 24 & 267 & & \\
& & \textit{incl. lacey grid} & 56 & 6 & 62 (23.2\%) & & \\
\midrule
\multirow{2}{*}{CarboSAMY-agg}
& \multirow{2}{*}{$\mu$SAM}
& Laboratory-generated  & 107 & 11 & 118 (100\%) & \multirow{2}{*}{--} & \multirow{2}{*}{$\sim$15} \\
& & \textit{incl. lacey grid} & 19 & 3 & 22 (18.6\%) & & \\
\midrule
\multirow{2}{*}{CarboSAMY-pp}
& \multirow{2}{*}{YOLO}
& Laboratory-generated  & 37 & 4 & 41 (100\%) & \multirow{2}{*}{2,042} & \multirow{2}{*}{$\sim$10} \\
& & \textit{incl. lacey grid} & 13 & 2 & 15 (36.6\%) & & \\
\midrule
\multirow{2}{*}{CarboSAMY-pp}
& \multirow{2}{*}{$\mu$SAM}
& Laboratory-generated  & 96 & 12 & 108 (100\%) & \multirow{2}{*}{--} & \multirow{2}{*}{$\sim$5} \\
& & \textit{incl. lacey grid} & 12 & 2 & 14 (13.0\%) & & \\
\bottomrule
\end{tabular}

\medskip
\begin{minipage}{\linewidth}
\footnotesize
\textit{Note:} Wildfire/biomass images are from~\cite{Nikookar2025WildfireDataset};
laboratory-generated images are from~\cite{Sapkota2026,Sapkota2026InPrep}.
Labels are bounding boxes for YOLO and image--mask pairs for $\mu$SAM. Only
the CarboSAMY-agg YOLO model classifies particles, so its labels are split
into aggregates (agg.) and tar balls; all other models use a single class.
Lacey-grid images are included in the particle-source counts and are not
additional images. Counts are reported separately for each model; images
shared between model datasets are counted within each relevant dataset.
Preparation times are approximate manual-effort estimates and exclude model
training and inference.
\end{minipage}
\end{table}

\begin{figure}[htbp]
\centering
\includegraphics[width=\linewidth]{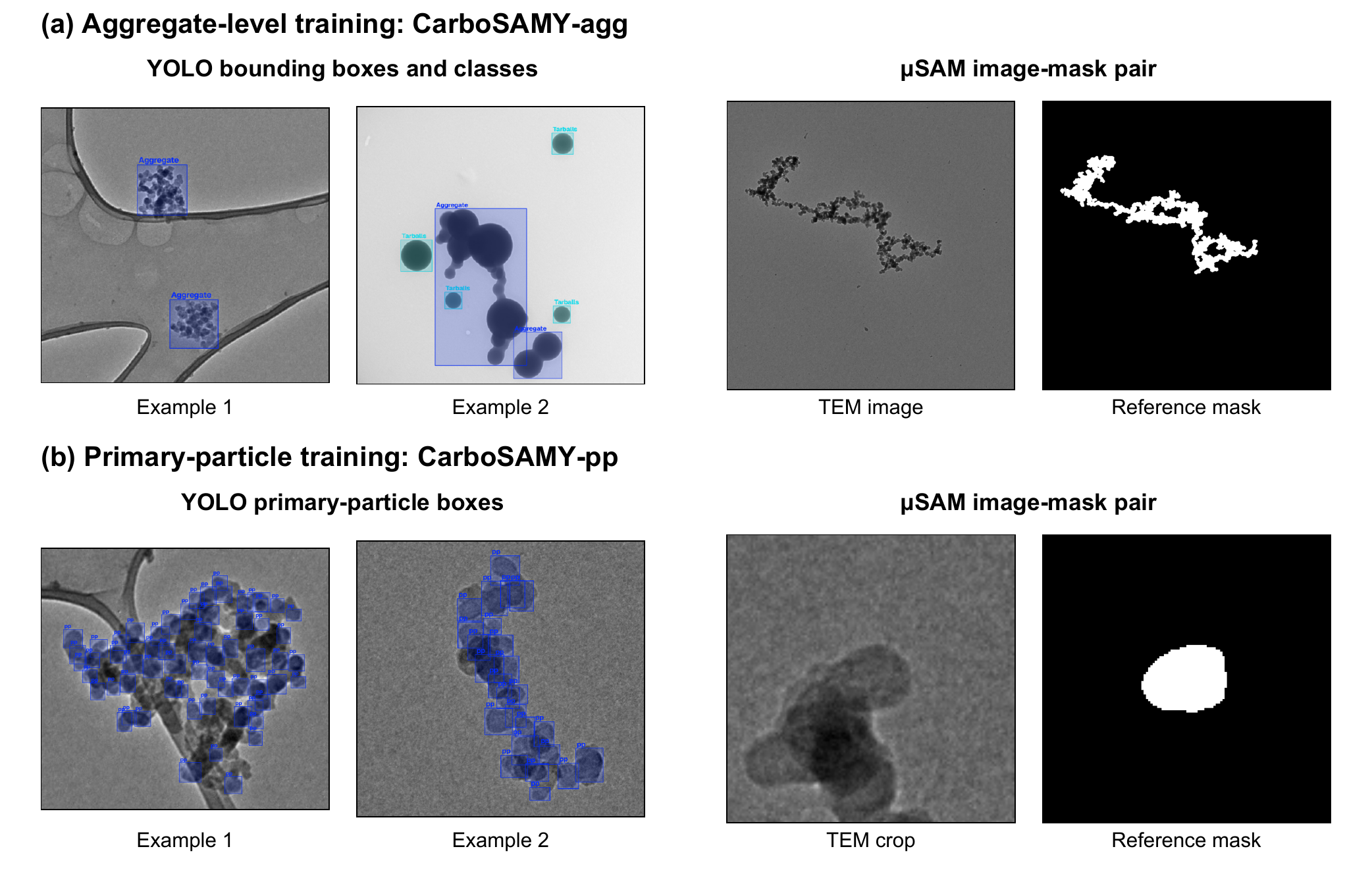}
\caption{Representative annotations used to prepare the training and validation datasets for (a) aggregate-level segmentation (CarboSAMY-agg) and (b) primary-particle extraction (CarboSAMY-pp). Left: YOLO images annotated with bounding boxes and class labels. The aggregate detector distinguishes soot aggregates and tar balls, whereas the primary-particle detector uses a single primary-particle class. Right: TEM images or crops and their corresponding reference masks for $\mu$SAM fine-tuning and validation. In the masks, white pixels indicate the annotated target and black pixels indicate the background.}
\label{fig:training_label_examples}
\end{figure}

\begin{figure}[htbp]
    \centering
    \includegraphics[
        width=\textwidth
    ]{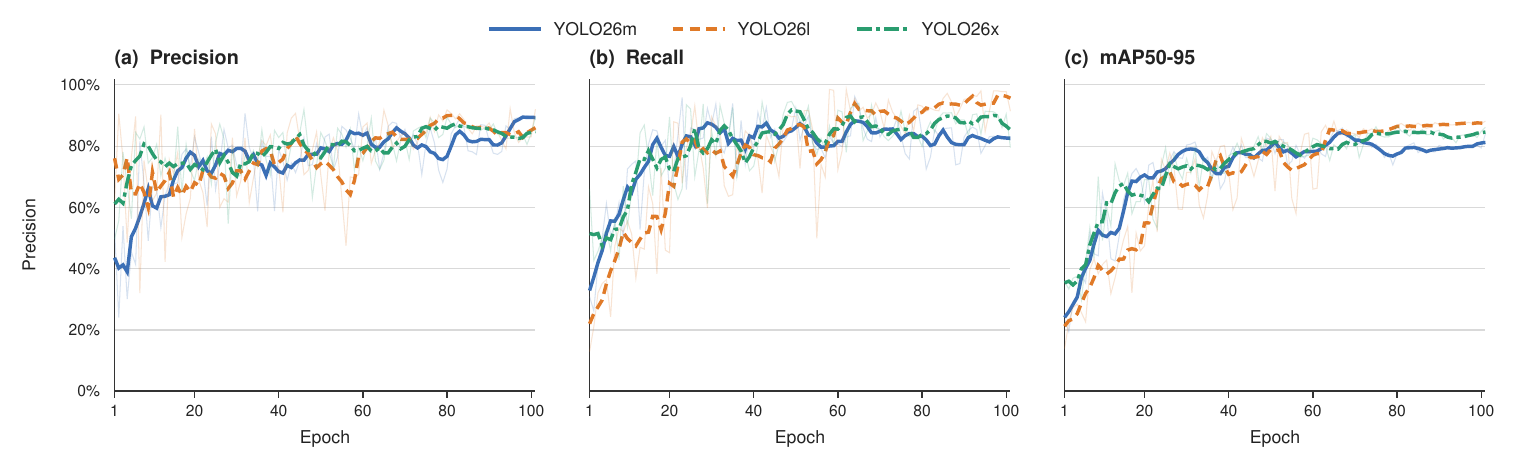}
    \caption{Validation precision, recall, and mAP50--95 during training of the YOLO26m, YOLO26l, and YOLO26x models. Faint lines show the values recorded at each epoch, while bold lines show five-epoch moving averages.}
    \label{fig:yolo_training_metrics}
\end{figure}

\begin{figure}[!htbp]
\centering
\begin{tikzpicture}
\begin{axis}[
    title={IoU Heatmap},
    xlabel={YOLO Image Size},
    ylabel={YOLO Confidence},
    width=0.78\textwidth,
    height=0.48\textwidth,
    enlargelimits=false,
    axis on top,
    colormap/viridis,
    colorbar,
    colorbar style={ylabel={IoU}},
    point meta min=0.639,
    point meta max=0.930,
    xtick={0,1,2,3,4,5},
    xticklabels={640,768,1024,1280,1536,2048},
    ytick={0,1,2,3,4,5,6,7},
    yticklabels={0.05,0.10,0.15,0.20,0.25,0.30,0.40,0.50},
    xmin=-0.5, xmax=5.5,
    ymin=-0.5, ymax=7.5,
    y dir=reverse,
]

\addplot[
    matrix plot*,
    mesh/cols=6,
    point meta=explicit,
    nodes near coords={\pgfmathprintnumber[fixed,precision=3]{\pgfplotspointmeta}},
    every node near coord/.append style={
        font=\scriptsize,
        text=black,
        anchor=center,
        inner sep=0pt
    },
] table [meta=z] {
x y z
0 0 0.904
1 0 0.929
2 0 0.922
3 0 0.923
4 0 0.914
5 0 0.914

0 1 0.906
1 1 0.930
2 1 0.922
3 1 0.924
4 1 0.909
5 1 0.891

0 2 0.893
1 2 0.927
2 2 0.922
3 2 0.922
4 2 0.906
5 2 0.877

0 3 0.894
1 3 0.928
2 3 0.926
3 3 0.923
4 3 0.906
5 3 0.876

0 4 0.894
1 4 0.929
2 4 0.912
3 4 0.918
4 4 0.882
5 4 0.863

0 5 0.894
1 5 0.929
2 5 0.911
3 5 0.907
4 5 0.882
5 5 0.827

0 6 0.892
1 6 0.921
2 6 0.900
3 6 0.869
4 6 0.848
5 6 0.777

0 7 0.869
1 7 0.912
2 7 0.794
3 7 0.826
4 7 0.777
5 7 0.639
};

\draw[red, line width=1.2pt]
    (axis cs:0.5,0.5) rectangle (axis cs:1.5,1.5);
    
\end{axis}
\end{tikzpicture}
\caption{Effect of YOLO image size and confidence threshold on segmentation IoU. The red outline indicates the configuration with the highest IoU against the manual reference masks. However, IoU alone does not establish the optimal configuration, as it does not distinguish systematic over-segmentation from under-segmentation, and the manual reference masks contain annotation uncertainty.}
\label{fig:iou_heatmap}
\end{figure}
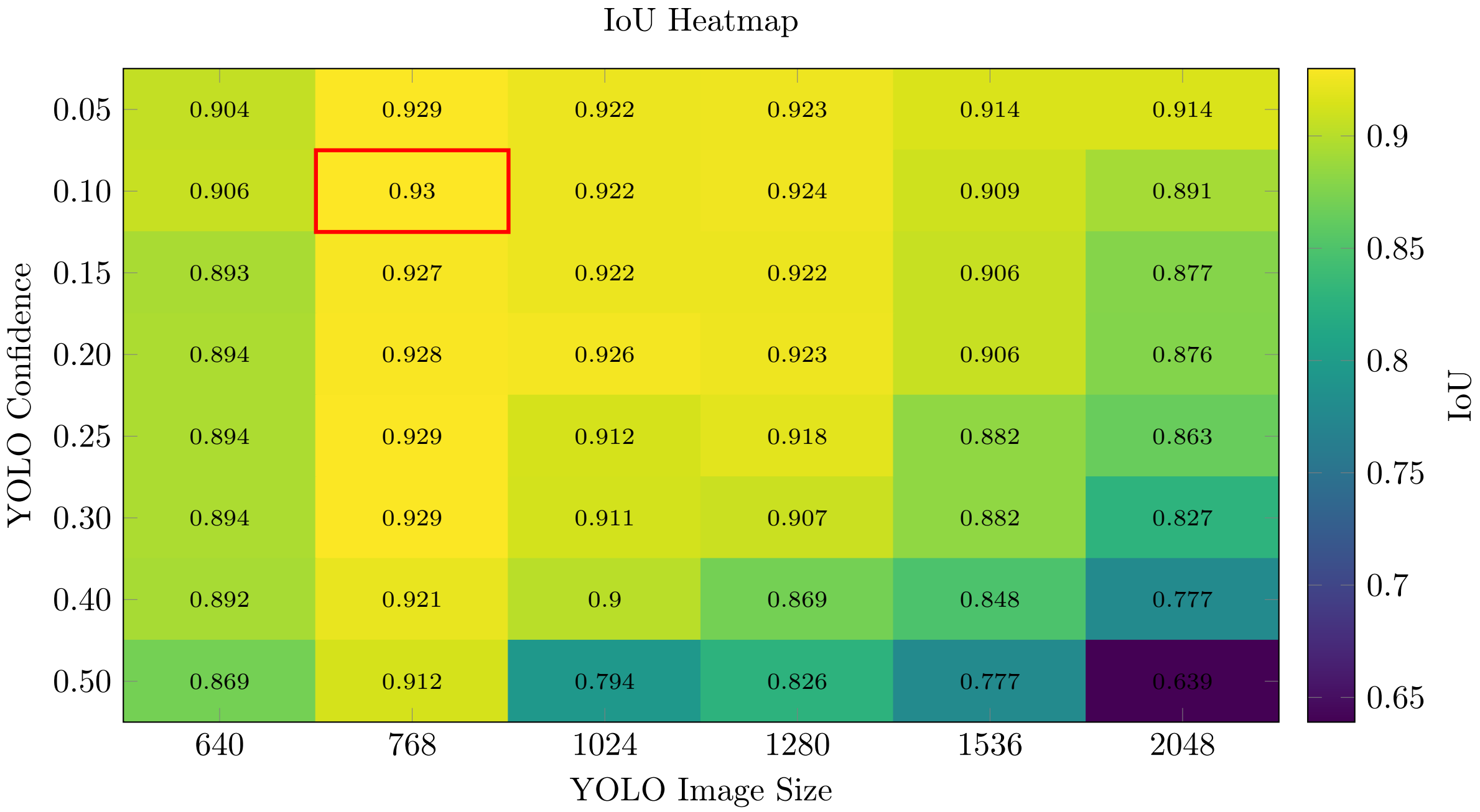

\begin{figure}[htbp]
    \centering
    \includegraphics[width=0.82\textwidth]
    {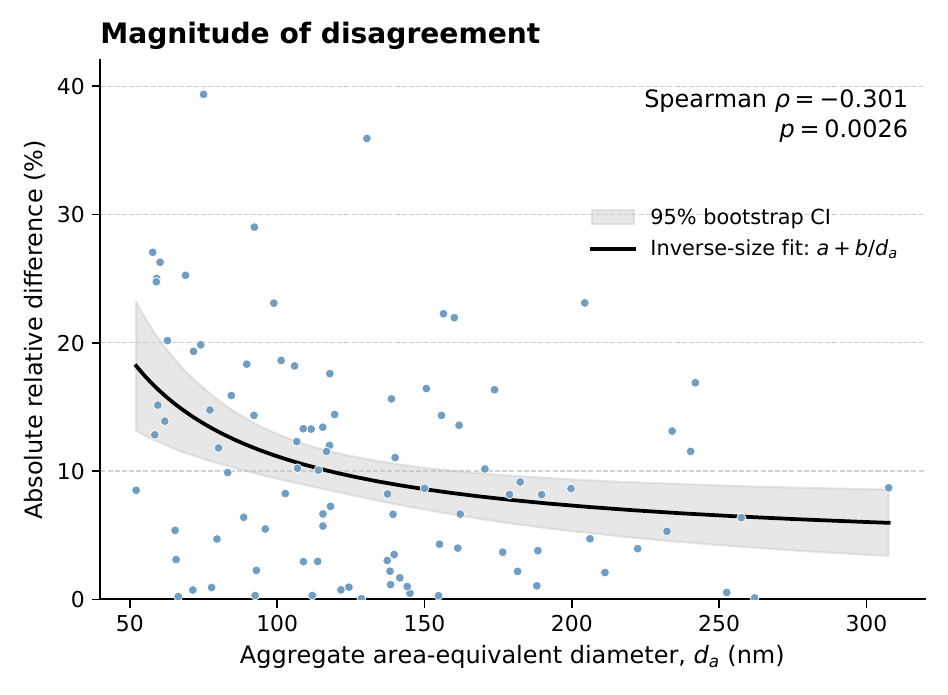}
    \caption{Magnitude of disagreement between two independent manual
    analyzers as a function of aggregate area-equivalent diameter,
    \(d_a\). Each point represents the absolute relative difference in
    mean primary-particle diameter for one aggregate. The solid line
    represents the inverse-size fit, and the shaded region indicates its
    95\% bootstrap confidence interval.}
    \label{fig:manualdifference}
\end{figure}

\end{document}